\PassOptionsToPackage{unicode}{hyperref}
\PassOptionsToPackage{hyphens}{url}
\PassOptionsToPackage{dvipsnames,svgnames,x11names}{xcolor}
\documentclass[
  12pt]{article}

\usepackage{amsmath,amssymb}
\usepackage[ruled]{algorithm2e}
\SetKwInput{KwIn}{Input}
\SetKwInput{KwOut}{Output}
\AtBeginDocument{\SetAlgoLongEnd}
\SetKwFor{For}{for}{do}{end for}
\SetKw{Return}{return}
\DontPrintSemicolon
\usepackage{iftex}
\ifPDFTeX
  \usepackage[T1]{fontenc}
  \usepackage[utf8]{inputenc}
  \usepackage{textcomp} 
\else 
  \usepackage[no-math]{fontspec}
  \defaultfontfeatures{Scale=MatchLowercase}
  \defaultfontfeatures[\rmfamily]{Ligatures=TeX,Scale=1}
\fi
\usepackage{lmodern}
\ifPDFTeX\else  
\fi
\IfFileExists{upquote.sty}{\usepackage{upquote}}{}
\IfFileExists{microtype.sty}{
  \usepackage[]{microtype}
  \UseMicrotypeSet[protrusion]{basicmath} 
}{}
\makeatletter
\@ifundefined{KOMAClassName}{
  \IfFileExists{parskip.sty}{%
    \usepackage{parskip}
  }{
    \setlength{\parindent}{0pt}
    \setlength{\parskip}{6pt plus 2pt minus 1pt}}
}{
  \KOMAoptions{parskip=half}}
\makeatother
\usepackage{xcolor}
\makeatletter
\ifx\paragraph\undefined\else
  \let\oldparagraph\paragraph
  \renewcommand{\paragraph}{
    \@ifstar
      \xxxParagraphStar
      \xxxParagraphNoStar
  }
  \newcommand{\xxxParagraphStar}[1]{\oldparagraph*{#1}\mbox{}}
  \newcommand{\xxxParagraphNoStar}[1]{\oldparagraph{#1}\mbox{}}
\fi
\ifx\subparagraph\undefined\else
  \let\oldsubparagraph\subparagraph
  \renewcommand{\subparagraph}{
    \@ifstar
      \xxxSubParagraphStar
      \xxxSubParagraphNoStar
  }
  \newcommand{\xxxSubParagraphStar}[1]{\oldsubparagraph*{#1}\mbox{}}
  \newcommand{\xxxSubParagraphNoStar}[1]{\oldsubparagraph{#1}\mbox{}}
\fi
\makeatother

\usepackage{longtable,booktabs,array}
\usepackage{calc} 
\usepackage{etoolbox}
\makeatletter
\patchcmd\longtable{\par}{\if@noskipsec\mbox{}\fi\par}{}{}
\makeatother
\IfFileExists{footnotehyper.sty}{\usepackage{footnotehyper}}{\usepackage{footnote}}
\makesavenoteenv{longtable}
\usepackage{graphicx}
\makeatletter
\def\maxwidth{\ifdim\Gin@nat@width>\linewidth\linewidth\else\Gin@nat@width\fi}
\def\maxheight{\ifdim\Gin@nat@height>\textheight\textheight\else\Gin@nat@height\fi}
\makeatother
\setkeys{Gin}{width=\maxwidth,height=\maxheight,keepaspectratio}
\makeatletter
\def\fps@figure{htbp}
\makeatother

\makeatletter
\@ifpackageloaded{caption}{}{\usepackage{caption}}
\AtBeginDocument{%
\ifdefined\contentsname
  \renewcommand*\contentsname{Table of contents}
\else
  \newcommand\contentsname{Table of contents}
\fi
\ifdefined\listfigurename
  \renewcommand*\listfigurename{List of Figures}
\else
  \newcommand\listfigurename{List of Figures}
\fi
\ifdefined\listtablename
  \renewcommand*\listtablename{List of Tables}
\else
  \newcommand\listtablename{List of Tables}
\fi
\ifdefined\figurename
  \renewcommand*\figurename{Figure}
\else
  \newcommand\figurename{Figure}
\fi
\ifdefined\tablename
  \renewcommand*\tablename{Table}
\else
  \newcommand\tablename{Table}
\fi
}
\@ifpackageloaded{float}{}{\usepackage{float}}
\floatstyle{ruled}
\@ifundefined{c@chapter}{\newfloat{codelisting}{h}{lop}}{\newfloat{codelisting}{h}{lop}[chapter]}
\floatname{codelisting}{Listing}

\makeatother
\makeatletter
\@ifpackageloaded{caption}{}{\usepackage{caption}}
\@ifpackageloaded{subcaption}{}{\usepackage{subcaption}}
\makeatother

\ifLuaTeX
  \usepackage{selnolig}  
\fi
\usepackage[]{natbib}
\setcitestyle{authoryear,round,semicolon,aysep={},yysep={,}}
\usepackage{bookmark}

\IfFileExists{xurl.sty}{\usepackage{xurl}}{} 
\hypersetup{
  pdftitle={Fission Cross-Validation for Binary Networks},
  colorlinks=true,
  linkcolor={blue},
  filecolor={Maroon},
  citecolor={Blue},
  urlcolor={Blue}}

\newcommand{\anon}{1}

\usepackage{amsthm}
\newtheorem{proposition}{Proposition}
\newtheorem{remark}{Remark}
\newtheorem{theorem}{Theorem}
\newtheorem{assumption}{Assumption}
\newtheorem{definition}{Definition}
\newtheorem{corollary}{Corollary}
\theoremstyle{definition}
\newtheorem{example}{Example}

\usepackage{xr}

\newcommand{\suppref}[1]{\ref*{S-#1}}

\DeclareCaptionFont{FCVsingle}{\renewcommand{\baselinestretch}{1}\selectfont}
\newcommand{\FCVtablesetup}{\renewcommand{\baselinestretch}{1}\footnotesize\renewcommand{\arraystretch}{1.08}}
\newcommand{\FCVtablesetupwide}{\renewcommand{\baselinestretch}{1}\scriptsize\renewcommand{\arraystretch}{1.08}}
\newcommand{\FCVgroupgap}{\addlinespace[3pt]}
\newcommand{\FCVpanel}[2]{\multicolumn{#1}{c}{\textnormal{#2}}}
\newcommand{\FCVfreq}{Percentage of correct (over\textbar{}under) selection}
\newcommand{\FCVmean}[1]{Mean of the number of over\textbar{}under selected #1}

\begin{document}

\def\spacingset#1{\renewcommand{\baselinestretch}%
{#1}\small\normalsize} \spacingset{1}


\if1\anon
{
  \title{\bf Fission Cross-Validation for Binary Networks}
  \author{Zhijing Wang$^{1}$ and Junhui Wang$^{2}$\\[6pt]
    {\normalsize $^{1}$School of Statistics, Beijing Normal University}\\
    {\normalsize $^{2}$Department of Statistics and Data Science, The Chinese University of Hong Kong}}
  \date{}
  \maketitle
} \fi

\if0\anon
{
  \bigskip
  \bigskip
  \bigskip
  \begin{center}
    {\LARGE\bf Fission Cross-Validation for Binary Networks}
\end{center}
  \medskip
} \fi

\bigskip
\begin{abstract}
Network data are prevalent in many fields. Many methods are available for fitting network models, but they typically assume that the model is specified in advance, which makes model selection a critical step. Existing selection methods are often tailored to particular models. Cross-validation is a general tool for model selection, but the classical network cross-validation (NCV) splits the data by nodes and edge cross-validation (ECV) by node pairs, leaving the training adjacency matrix incomplete. We propose a simple method called fission cross-validation (FCV), leveraging data fission for the Bernoulli distribution. Unlike traditional data splitting, FCV splits information by flipping the edge of each node pair with small probability, yielding a fully observed training network without completion. Validation includes every pair and uses the explicit conditional distribution of the original network given the training network. We apply FCV to the stochastic block model, random dot product graph, and latent eigenmodel, and show that the probability of underfitting tends to zero. For the latent eigenmodel, we also establish a convergence rate for the maximum likelihood estimator after fission and give an algorithm for it. Extensive simulations show that FCV is generally more accurate than NCV and ECV, with higher agreement across repeated splits and less computing time than ECV, and real data analysis also illustrates the method.
\end{abstract}

\noindent%
\vfill

\newpage
\spacingset{1.8} 

\section{Introduction}\label{sec:intro}

Network data have received sustained attention in the literature \citep{Kolaczyk2009,Fienberg2012,MiaoLi2023}. Applications span many fields, such as social networks \citep{GirvanNewman2002}, information and scientific collaboration networks \citep{JiJin2016,CraneXu2024}, and network structure in biology and medicine \citep{BaderHogue2003,Wang2024}. A variety of statistical models have been proposed to characterize network structure. Commonly used models include the Erd\H{o}s--R\'enyi model \citep{ErdosRenyi1959}, the stochastic block model \citep[SBM;][]{HollandLaskeyLeinhardt1983}, the degree-corrected stochastic block model \citep[DCSBM;][]{KarrerNewman2011}, the random dot product graph \citep[RDPG;][]{YoungScheinerman2007,XieXu2023}, and the latent eigenmodel \citep[LEM;][]{Hoff2008,MarrsFosdick2023}. Before fitting these models, one must first determine the number of communities in the SBM, the rank of the RDPG, or the embedding dimension of the LEM. This model selection step is critical, as an inappropriate choice affects the subsequent estimation and interpretation \citep{LuboldChandrasekharMcCormick2023}.

Existing methods for network model selection fall roughly into the following categories. The first category is based on the likelihood \citep{WangBickel2017,Hu2020,MaSuZhang2021}, and the second is based on eigenvalues \citep{Lei2016,LeLevina2022,Hwang2024}. Sequential goodness-of-fit procedures also provide approaches to selecting the number of communities \citep{Jin2023,ZhangAmini2023}. These approaches are typically tailored to particular network models. The third is based on cross-validation, which does not depend on the specific form of the model and is therefore more widely applicable. However, only a single network is usually observed and there are no independent replicates to split, so cross-validation for networks requires specially designed splitting schemes. \citet{ChenLei2018} proposed network cross-validation (NCV), which splits the data by nodes and is used to select the number of communities in the SBM and the DCSBM. \citet{LiLevinaZhu2020} proposed edge cross-validation (ECV), which splits the data by node pairs and can be applied to more general model selection problems. However, the missing entries in the training adjacency matrix must be filled in before the candidate models can be fitted, for example by setting them to zero and rescaling or by matrix completion \citep{LiLevinaZhu2020}, which complicates the procedure. In addition, the completion step of ECV requires the connection probability matrix to be of low rank, which generally does not hold for network embedding models \citep{HoffRafteryHandcock2002,Hoff2008,MaMaYuan2020}.

In this article, we consider model selection for binary networks and propose a new cross-validation method, called fission cross-validation (FCV), by leveraging data fission for the Bernoulli distribution \citep{Leiner2025}. Loosely speaking, data fission uses external randomization to decompose a random variable into two parts such that the distribution of one part and the conditional distribution of the other part given the first are both of known form (refer to \citealp{Neufeld2024}; \citealp{Leiner2025}; and the references therein for further details). For a Bernoulli variable, this amounts to flipping its value with a small probability. Given the flipped value, the original variable still follows a Bernoulli distribution, and its success probability has an explicit expression. Our FCV method first applies fission to the network data, flipping the edge of each node pair independently with a small probability. This step yields a training network, and the original network is used for validation under the conditional distribution given the training network. Then, because the training network is a fully observed binary network, each candidate model can be fitted to it directly. The conditional distribution has an explicit form. For each candidate model, we plug the estimated connection probabilities into the formula for the conditional success probability and compute the validation loss over all node pairs. We then select the candidate model with the smallest loss.

FCV has two advantages over NCV and ECV. First, its way of splitting the data is more general. NCV splits the data by nodes and ECV by node pairs, so in a single split each node pair is used entirely for training or entirely for validation. FCV instead makes a continuous split that divides the information in each node pair between training and validation, so every node pair is used for both. Second, FCV is simpler. The training network is fully observed, so no completion is needed. As a result, FCV avoids the low-rank assumption on the connection probability matrix that the completion step of ECV requires.

The main contributions of this article are threefold. First, on the methodological side, we propose FCV. It is simple and general, is not restricted to any specific model, and provides a unified approach to model selection for binary networks. We apply it to select the rank of the RDPG, the number of communities in the SBM, and the embedding dimension of the LEM. Second, on the theoretical side, we show that, under each of these three models, the probability that FCV underestimates the rank, the number of communities, or the embedding dimension tends to zero. For the LEM, fission changes the connection probabilities of the training network, which no longer take the standard logistic form. We provide an algorithm for computing the maximum likelihood estimator and establish the convergence rate of this estimator. Third, on the computational side, we provide algorithms that are easy to implement, and we develop an easy-to-use R package named \texttt{fcv} implementing the proposed approaches, which can be used as a drop-in replacement for existing network cross-validation methods such as NCV and ECV.

The rest of this article is organized as follows. Section~\ref{sec:method} introduces the general FCV procedure and its basic properties. Section~\ref{sec:models} applies FCV to the RDPG, the SBM, and the LEM and presents the corresponding algorithms and theoretical results. Section~\ref{sec:simulation} reports simulation studies, Section~\ref{sec:realdata} analyzes a high school contact network, and Section~\ref{sec:discussion} concludes with a discussion. The proofs and additional numerical results are relegated to the Supplementary Materials.

\section{Fission Cross-Validation}\label{sec:method}

Consider an undirected binary network with $n$ nodes and no self-loops. Let $\mathbf A=(A_{ij})\in\{0,1\}^{n\times n}$ denote its adjacency matrix, which satisfies $A_{ij}=A_{ji}$ and $A_{ii}=0$. We assume that the entries $A_{ij}$ with $1\le i<j\le n$ are mutually independent and that $A_{ij}\sim\operatorname{Bernoulli}(M_{ij})$, where $\mathbf M=(M_{ij})$ is the connection probability matrix. Let $\mathcal C=\{C_1,\ldots,C_{K_{\max}}\}$ be the set of candidate models, which contains $K_{\max}$ models. We assume that the true model belongs to $\mathcal C$ and denote it by $C_K$. Our goal is to select $C_K$ from $\mathcal C$. This section introduces the general FCV procedure, which does not depend on the form of the candidate models.

\subsection{Fission of a Network}\label{sec:fission}

\begin{figure}[!htbp]
  \centering
  \includegraphics[width=0.8\linewidth]{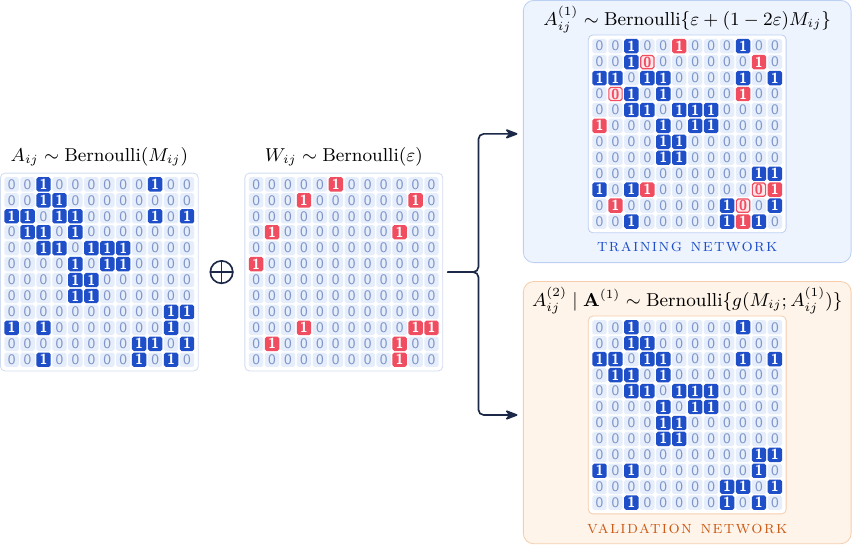}
\caption{Bernoulli fission of the original network into a training network and a validation network. The entries with $W_{ij}=1$ are shown in red. The training network is obtained from the original network by flipping $A_{ij}$ to $1-A_{ij}$ at these entries. The validation network is the original network under the conditional distribution given the training network. The distribution of the entries is given, and the function $g$ is defined in Proposition~\ref{prop:fission}.}
  \label{fig:overview}
\end{figure}

Fix a fission parameter $\varepsilon\in(0,1/2)$. For $1\le i<j\le n$, draw $W_{ij}\sim\operatorname{Bernoulli}(\varepsilon)$ independently, and independently of $\mathbf A$. Set $W_{ji}=W_{ij}$ and $W_{ii}=0$, and let
\begin{equation*}
A^{(1)}_{ij}=A_{ij}(1-W_{ij})+(1-A_{ij})W_{ij},\qquad A^{(2)}_{ij}=A_{ij}.
\end{equation*}
In other words, each $A_{ij}$ is flipped to $1-A_{ij}$ with probability $\varepsilon$ and is left unchanged with probability $1-\varepsilon$. We call $\mathbf A^{(1)}$ the training network and $\mathbf A^{(2)}=\mathbf A$ the validation network, and Figure~\ref{fig:overview} illustrates this construction. For a single Bernoulli variable, this is the data fission of \citet{Leiner2025}, which we apply here to every node pair of the network. \citet{AncellWittenKessler2025} used the same construction for inference on connectivity parameters after community estimation. Here we use the resulting conditional distribution to compare the performance of the candidate models. Because the network is undirected, it suffices to apply fission to the node pairs with $i<j$. Indeed, the same fission construction can also be applied to directed networks without self-loops in which the edge indicators of the ordered node pairs are mutually independent. In that case, we flip the edge of each ordered node pair with $i\ne j$ independently and compute the validation loss over these node pairs.

The following proposition gives the distribution of the training network and the conditional distribution of the validation network.

\begin{proposition}\label{prop:fission}
The training and validation networks have the following properties.
\begin{enumerate}
\item[(a)] For each $i<j$,
\begin{equation*}
A^{(1)}_{ij}\sim\operatorname{Bernoulli}\{\varepsilon+(1-2\varepsilon)M_{ij}\}.
\end{equation*}
\item[(b)] Conditional on $\mathbf A^{(1)}$, the variables $\{A^{(2)}_{ij}:i<j\}$ are mutually independent, and
\begin{equation*}
A^{(2)}_{ij}\mid\mathbf A^{(1)}\sim\operatorname{Bernoulli}\{g(M_{ij};A^{(1)}_{ij})\},
\end{equation*}
where
\begin{equation*}
g(m;1)=\frac{(1-\varepsilon)m}{\varepsilon+(1-2\varepsilon)m},\qquad
g(m;0)=\frac{\varepsilon m}{1-\varepsilon-(1-2\varepsilon)m}.
\end{equation*}
\item[(c)] For $m\in(0,1)$ and $a\in\{0,1\}$,
\begin{equation*}
\operatorname{logit}\{g(m;a)\}=\operatorname{logit}(m)+(2a-1)\log\frac{1-\varepsilon}{\varepsilon}.
\end{equation*}
\end{enumerate}
\end{proposition}

The proof of Proposition~\ref{prop:fission} is given in the Supplementary Materials, and parts (a) and (b) for a single node pair follow from \citet{Leiner2025}. The connection probability of the training network is $\varepsilon+(1-2\varepsilon)M_{ij}$, which differs from $M_{ij}$ only by a known affine transformation, so the fitting of the candidate models can be adjusted accordingly. By part (b), conditional on the training network, each edge indicator $A_{ij}$ in the original network still follows a Bernoulli distribution with success probability $g(M_{ij};A^{(1)}_{ij})$, where $g$ is a known function. FCV uses the original observations as the validation set, but the validation is carried out under the conditional distribution given the training network. Part (c) shows how fission shifts the parameter.

The parameter $\varepsilon$ determines how the information in each node pair is divided between training and validation. The smaller $\varepsilon$ is, the closer the training network is to the original network, so more information is left for training and less for validation. As $\varepsilon$ tends to $1/2$, the distribution of $A^{(1)}_{ij}$ tends to $\operatorname{Bernoulli}(1/2)$, and the training network no longer contains information about $\mathbf M$. We therefore restrict $\varepsilon$ to $(0,1/2)$. This division can be quantified by the Fisher information, and the derivation is given in the Supplementary Materials.

\subsection{Validation and Model Selection}\label{sec:validation}

We fit each candidate model $C_k$ using only the training network $\mathbf A^{(1)}$. The resulting estimate $\widehat{\mathbf M}_k$ of the connection probability matrix has all its entries in $[0,1]$. Plugging it into the conditional probability in Proposition~\ref{prop:fission}(b) gives the prediction for the validation network,
\begin{equation*}
\widehat M^{(2)}_{k,ij}=g(\widehat M_{k,ij};A^{(1)}_{ij}),\qquad 1\le i<j\le n.
\end{equation*}
We measure the discrepancy between the prediction and the validation network by the sum of squared errors (SSE) or the binomial deviance (Dev),
\begin{equation*}
\begin{gathered}
\mathcal L^{\mathrm{SSE}}_k(\widehat{\mathbf M}^{(2)}_k,\mathbf A^{(2)})=\sum_{1\le i<j\le n}\bigl(A^{(2)}_{ij}-\widehat M^{(2)}_{k,ij}\bigr)^2,\\
\mathcal L^{\mathrm{Dev}}_k(\widehat{\mathbf M}^{(2)}_k,\mathbf A^{(2)})=-\sum_{1\le i<j\le n}\bigl\{A^{(2)}_{ij}\log\widehat M^{(2)}_{k,ij}+(1-A^{(2)}_{ij})\log(1-\widehat M^{(2)}_{k,ij})\bigr\},
\end{gathered}
\end{equation*}
where the binomial deviance is defined as the negative log-likelihood. FCV selects the candidate model $C_{\widehat K}$ with the smallest validation loss, where
\begin{equation*}
\widehat K=\operatorname*{arg\,min}_{1\le k\le K_{\max}}\mathcal L_k(\widehat{\mathbf M}^{(2)}_k,\mathbf A^{(2)}),
\end{equation*}
and $\mathcal L_k$ is either $\mathcal L^{\mathrm{SSE}}_k$ or $\mathcal L^{\mathrm{Dev}}_k$. Algorithm~\ref{alg:fcv} summarizes this recipe, in which only the fitting step depends on the model.

\begin{algorithm}[!htbp]
\spacingset{1}
\caption{The general FCV procedure.}\label{alg:fcv}
\KwIn{Adjacency matrix $\mathbf A$, fission parameter $\varepsilon\in(0,1/2)$, set of candidate models $\mathcal C=\{C_1,\ldots,C_{K_{\max}}\}$, and loss $\mathcal L$ (SSE or Dev).}
\KwOut{The selected model $C_{\widehat K}$.}
For $1\le i<j\le n$, independently generate $W_{ij}\sim\operatorname{Bernoulli}(\varepsilon)$ and construct $A^{(1)}_{ij}=A_{ij}(1-W_{ij})+(1-A_{ij})W_{ij}$ and $A^{(2)}_{ij}=A_{ij}$. Symmetrize the matrices and set their diagonals to zero.\;
\For{$k=1,\ldots,K_{\max}$}{
\underline{\textbf{Training}}\;
Fit model $C_k$ using only $\mathbf A^{(1)}$ to obtain $\widehat{\mathbf M}_k$.\;
\underline{\textbf{Validation}}\;
For $1\le i<j\le n$, compute $\widehat M^{(2)}_{k,ij}=g(\widehat M_{k,ij};A^{(1)}_{ij})$, and then evaluate $\mathcal L_k(\widehat{\mathbf M}^{(2)}_k,\mathbf A^{(2)})$.\;
}
\Return{$C_{\widehat K}$, where $\widehat K=\operatorname*{arg\,min}_{1\le k\le K_{\max}}\mathcal L_k(\widehat{\mathbf M}^{(2)}_k,\mathbf A^{(2)})$.}\;
\end{algorithm}

Let $\mathbf M^{(2)}=\mathbb{E}(\mathbf A^{(2)}\mid\mathbf A^{(1)})$, whose entries for $i<j$ are $M^{(2)}_{ij}=g(M_{ij};A^{(1)}_{ij})$, the true conditional success probabilities given the training network. The following proposition spells out what the validation loss measures.

\begin{proposition}\label{prop:risk}
Suppose that $\widehat{\mathbf M}_k$ depends only on $\mathbf A^{(1)}$ and that all entries of $\widehat{\mathbf M}^{(2)}_k$ belong to $[0,1]$. Then the following identities hold.
\begin{enumerate}
\item[(a)] For SSE,
\begin{equation*}
\mathbb{E}\bigl\{\mathcal L^{\mathrm{SSE}}_k(\widehat{\mathbf M}^{(2)}_k,\mathbf A^{(2)})\mid\mathbf A^{(1)}\bigr\}
=\sum_{1\le i<j\le n}M^{(2)}_{ij}(1-M^{(2)}_{ij})+\sum_{1\le i<j\le n}\bigl(\widehat M^{(2)}_{k,ij}-M^{(2)}_{ij}\bigr)^2.
\end{equation*}
\item[(b)] For binomial deviance,
\begin{equation*}
\mathbb{E}\bigl\{\mathcal L^{\mathrm{Dev}}_k(\widehat{\mathbf M}^{(2)}_k,\mathbf A^{(2)})\mid\mathbf A^{(1)}\bigr\}
=\sum_{1\le i<j\le n}H(M^{(2)}_{ij})+\sum_{1\le i<j\le n}D_{\mathrm{KL}}\bigl(M^{(2)}_{ij}\,\Vert\,\widehat M^{(2)}_{k,ij}\bigr),
\end{equation*}
\end{enumerate}
where $H(p)=-p\log p-(1-p)\log(1-p)$ and $D_{\mathrm{KL}}(p\Vert q)=p\log(p/q)+(1-p)\log\{(1-p)/(1-q)\}$. At the endpoints, we use the standard conventions for the Kullback--Leibler (KL) divergence, with $0\log0=0$.
\end{proposition}

The first term on the right side of each identity does not depend on $k$. Therefore, comparing the validation losses of different candidate models amounts to comparing the discrepancies between their predictions $\widehat{\mathbf M}^{(2)}_k$ and the true conditional probabilities $\mathbf M^{(2)}$, where SSE corresponds to the squared distance and binomial deviance corresponds to the KL divergence. Proposition~\ref{prop:risk} holds for any $\widehat{\mathbf M}_k$ obtained from the training network only and does not depend on the form of the model.

The result of a single fission depends on the randomly generated $W_{ij}$. Stability selection reduces the effect of such randomness by repeating the selection over many random splits of the data \citep{MeinshausenBuhlmann2010}. In the same spirit, we repeat the fission independently $R$ times. Each time, one model is selected by Algorithm~\ref{alg:fcv}, and the final choice is the most frequently selected model, with ties broken in favor of the smallest index.

\begin{remark}\label{rem:tuning}
The candidates in $\mathcal C$ can also be different values of a tuning parameter, in which case FCV selects this parameter. For example, the estimation of the connection probability matrix under graphon models usually depends on tuning parameters. Just like ECV \citep{LiLevinaZhu2020}, FCV can be used to select such parameters, for instance the parameter that controls the degree of smoothing in the neighborhood smoothing method of \citet{ZhangLevinaZhu2017}.
\end{remark}

\section{Applications to Network Models}\label{sec:models}

In this section, we apply FCV to model selection for the RDPG, the SBM, and the LEM. Let $\|\cdot\|$, $\|\cdot\|_F$, and $\|\cdot\|_\infty$ denote the spectral norm, the Frobenius norm, and the maximum absolute entry of a matrix, and let $\sigma_j(\cdot)$ denote the $j$th largest singular value.

\subsection{Random Dot Product Graph}\label{sec:rdpg}

The RDPG is a typical example of a low-rank network model \citep{Athreya2018}. It assumes that $\mathbf M=\mathbf X\mathbf X^{\top}$, where $\mathbf X\in\mathbb{R}^{n\times K}$ has full column rank and its rows are the latent positions of the nodes \citep{YoungScheinerman2007}. In this case, $\mathbf M$ is a symmetric matrix of rank $K$. The results in this subsection hold for general real symmetric connection probability matrices of rank $K$. The candidate model $C_k$ consists of such models of rank $k$, and the quantity to be selected is the rank $K=\operatorname{rank}(\mathbf M)$.

The connection probability of the training network is $\varepsilon+(1-2\varepsilon)M_{ij}$, so we first debias the training network. Define the debiased matrix $\widetilde{\mathbf A}^{(1)}$ by $\widetilde A^{(1)}_{ij}=(A^{(1)}_{ij}-\varepsilon)/(1-2\varepsilon)$ for $i\ne j$ and $\widetilde A^{(1)}_{ii}=0$. By Proposition~\ref{prop:fission}(a), $\mathbb{E}\widetilde A^{(1)}_{ij}=M_{ij}$ for $i\ne j$. For a candidate $k$, let $S_H(\cdot,k)$ denote the truncated singular value decomposition of rank at most $k$, and take
\begin{equation*}
\widehat M_{k,ij}=\min\bigl[1,\max\bigl\{0,\bigl[S_H(\widetilde{\mathbf A}^{(1)},k)\bigr]_{ij}\bigr\}\bigr].
\end{equation*}
Algorithm~\ref{alg:rdpg} gives the FCV procedure for the RDPG, in which the loss is SSE.

\begin{algorithm}[!htbp]
\spacingset{1}
\caption{FCV algorithm for RDPG.}\label{alg:rdpg}
\KwIn{Adjacency matrix $\mathbf A$, fission parameter $\varepsilon\in(0,1/2)$, and largest candidate value $K_{\max}$.}
\KwOut{$\widehat K$.}
For $1\le i<j\le n$, independently generate $W_{ij}\sim\operatorname{Bernoulli}(\varepsilon)$ and construct $A^{(1)}_{ij}=A_{ij}(1-W_{ij})+(1-A_{ij})W_{ij}$ and $A^{(2)}_{ij}=A_{ij}$. Symmetrize the matrices and set their diagonals to zero.\;
Compute $\widetilde A^{(1)}_{ij}=(A^{(1)}_{ij}-\varepsilon)/(1-2\varepsilon)$ for $i\ne j$, and set $\widetilde A^{(1)}_{ii}=0$.\;
\For{$k=1,\ldots,K_{\max}$}{
\underline{\textbf{Training}}\;
Compute $S_H(\widetilde{\mathbf A}^{(1)},k)$ and clip its entries to $[0,1]$ to obtain $\widehat{\mathbf M}_k$.\;
\underline{\textbf{Validation}}\;
For $1\le i<j\le n$, compute $\widehat M^{(2)}_{k,ij}=g(\widehat M_{k,ij};A^{(1)}_{ij})$, and then evaluate
$\mathcal L^{\mathrm{SSE}}_k(\widehat{\mathbf M}^{(2)}_k,\mathbf A^{(2)})=\sum_{1\le i<j\le n}(A^{(2)}_{ij}-\widehat M^{(2)}_{k,ij})^2$.\;
}
\Return{$\widehat K=\operatorname*{arg\,min}_{1\le k\le K_{\max}}\mathcal L^{\mathrm{SSE}}_k(\widehat{\mathbf M}^{(2)}_k,\mathbf A^{(2)})$.}\;
\end{algorithm}

We first examine the estimation error of the training step.

\begin{theorem}\label{thm:training}
Suppose that $0\le M_{ij}\le\min\{1,d/n\}$ for all $i,j$, let $d^{(1)}=(1-2\varepsilon)d+n\varepsilon$, and let $\widehat{\mathbf M}_K$ be the estimator obtained by Algorithm~\ref{alg:rdpg} for the candidate value $K$. Then the following conclusions hold.
\begin{enumerate}
\item[(a)] With probability tending to one,
\begin{equation*}
\|\widetilde{\mathbf A}^{(1)}-\mathbf M\|
\le\frac{C\sqrt{d^{(1)}}}{1-2\varepsilon}+\max_iM_{ii}
\le\frac{C'\sqrt{d^{(1)}}}{1-2\varepsilon},
\end{equation*}
where $\max_iM_{ii}\le\min\{d/n,1\}$.
\item[(b)] The estimator satisfies
\begin{equation*}
\frac{\|\widehat{\mathbf M}_K-\mathbf M\|_F^2}{n^2}
\le\frac{\|S_H(\widetilde{\mathbf A}^{(1)},K)-\mathbf M\|_F^2}{n^2}
=O_p\!\left(\frac{Kd^{(1)}}{n^2(1-2\varepsilon)^2}\right).
\end{equation*}
\end{enumerate}
\end{theorem}

The rates in Theorem~\ref{thm:training} are in line with existing results for low-rank network models. For a network whose maximum expected degree is at most $d$, \citet{LeiRinaldo2015} showed that the adjacency matrix satisfies $\|\mathbf A-\mathbf M\|\le C\sqrt d$ with high probability. The quantity $d^{(1)}$ in Theorem~\ref{thm:training}(a) is the counterpart of $d$ for the training network, and the factor $(1-2\varepsilon)^{-1}$ is the price of debiasing. For a connection probability matrix of rank $K$, the leading term of the Frobenius error bound in \citet{LiLevinaZhu2020} is $Kd/(n^2p)$, where $p$ is the proportion of node pairs used for training, and Theorem~\ref{thm:training}(b) has the same form.

The result on rank selection requires the following assumption.

\begin{assumption}\label{ass:1}
Let $\mathbf M=\rho_n\mathbf M^0$, where $\rho_n>0$ is the sparsity parameter and $\mathbf M^0$ is a real symmetric matrix with all entries in $[0,1]$, and suppose that
\begin{equation*}
\operatorname{rank}(\mathbf M^0)=K\ge1,
\qquad \sigma_K(\mathbf M^0)\ge\frac{n}{\psi},
\end{equation*}
where $\psi>0$ is a fixed constant. In addition, $0\le M_{ij}\le1$ for all $i,j$.
\end{assumption}

Assumption~\ref{ass:1} sets the scale of the connection probabilities at $\rho_n$ and that of the weakest nonzero signal at $n\rho_n$, so that low-rank fitting can distinguish the true rank from smaller ranks. Assumption 1 of \citet{LiLevinaZhu2020} uses a similar scaling.

With Theorem~\ref{thm:training} in hand, we obtain the following theoretical guarantee for rank selection by Algorithm~\ref{alg:rdpg}.

\begin{theorem}\label{thm:rdpg}
Suppose that Assumption~\ref{ass:1} holds. Let $\widehat K$ be the rank selected by Algorithm~\ref{alg:rdpg}, and let $\lambda_n=n\rho_n$, which is the order of the expected degree. If $\lambda_n/\sqrt n\to\infty$, then the probability of underestimating the rank tends to zero:
\begin{equation*}
\mathbb{P}(\widehat K<K)\longrightarrow0.
\end{equation*}
\end{theorem}

Theorem~\ref{thm:rdpg} shows that the probability that FCV underestimates the rank tends to zero as long as the expected degree grows faster than $\sqrt n$. This guarantee is one-sided, which is consistent with existing theory for cross-validation. In linear models, leave-one-out cross-validation may select redundant variables \citep{Shao1993}. In factor models, \citet{JinMiaoSu2021} showed that the probability that cross-validation underestimates the number of factors tends to zero. For Poisson factor models, \citet{Wang2026} established the same guarantee against underestimation for their validation criterion based on data thinning. In network models, asymptotic guarantees against underestimation have also been established for NCV and ECV \citep{ChenLei2018,LiLevinaZhu2020}.

\begin{remark}\label{rem:mode}
When the fission is repeated $R$ times, let $\widehat K_1,\ldots,\widehat K_R$ denote the ranks selected in the individual repetitions, and let $\widehat K_{\mathrm{mode}}$ denote the most frequently selected rank. If $\widehat K_{\mathrm{mode}}<K$, then $\widehat K_r<K$ for at least one $r$. Hence, for fixed $R$,
\begin{equation*}
\mathbb{P}(\widehat K_{\mathrm{mode}}<K)\le\sum_{r=1}^R\mathbb{P}(\widehat K_r<K)=R\,\mathbb{P}(\widehat K_1<K)\longrightarrow0.
\end{equation*}
The same argument applies whenever the selection from a single fission underestimates with probability tending to zero.
\end{remark}

\subsection{Stochastic Block Model}\label{sec:sbm}

The SBM is a workhorse model in network analysis \citep{RoheChatterjeeYu2011,LeiRinaldo2015}. It assumes that the nodes belong to $K$ communities \citep{HollandLaskeyLeinhardt1983}. Let $c_i\in\{1,\ldots,K\}$ denote the community label of node $i$, and let $\mathbf Z\in\{0,1\}^{n\times K}$ be the membership matrix with $Z_{il}=\mathbf1_{\{c_i=l\}}$. Then $\mathbf M=\mathbf Z\mathbf B\mathbf Z^{\top}$, where $\mathbf B$ is a $K\times K$ symmetric matrix. The candidate model $C_k$ is the SBM with $k$ communities, and the quantity to be selected is the number of communities $K$.

We fit the model on the debiased matrix $\widetilde{\mathbf A}^{(1)}$. For a candidate $k$, we first apply spectral clustering to $\widetilde{\mathbf A}^{(1)}$ to obtain the community labels and then estimate the block probabilities by the averages of $\widetilde A^{(1)}_{ij}$ within the blocks. The estimated block probabilities are clipped to $[0,1]$ for SSE and to $[n^{-3},1-n^{-3}]$ for binomial deviance, where the latter ensures the numerical stability of the logarithms. Algorithm~\ref{alg:sbm} gives the procedure.

\begin{algorithm}[!htbp]
\spacingset{1}
\caption{FCV algorithm for SBM.}\label{alg:sbm}
\KwIn{Adjacency matrix $\mathbf A$, fission parameter $\varepsilon\in(0,1/2)$, largest candidate value $K_{\max}$, and loss $\mathcal L$ (SSE or Dev).}
\KwOut{$\widehat K$.}
For $1\le i<j\le n$, independently generate $W_{ij}\sim\operatorname{Bernoulli}(\varepsilon)$ and construct $A^{(1)}_{ij}=A_{ij}(1-W_{ij})+(1-A_{ij})W_{ij}$ and $A^{(2)}_{ij}=A_{ij}$. Symmetrize the matrices and set their diagonals to zero.\;
Compute $\widetilde A^{(1)}_{ij}=(A^{(1)}_{ij}-\varepsilon)/(1-2\varepsilon)$ for $i\ne j$, and set $\widetilde A^{(1)}_{ii}=0$.\;
\For{$k=1,\ldots,K_{\max}$}{
\underline{\textbf{Training}}\;
Form $\widehat{\mathbf U}$ from the $k$ orthonormal eigenvectors of $\widetilde{\mathbf A}^{(1)}$ corresponding to the largest eigenvalues in absolute value. Apply $k$-means to the rows of $\widehat{\mathbf U}$ to obtain the labels $\widehat{\boldsymbol c}$.\;
For $1\le l_1,l_2\le k$, compute the block mean
\begin{equation*}
\widehat B^{\mathrm{raw}}_{l_1l_2}=\frac{\displaystyle\sum_{1\le i,j\le n,\ i\ne j,\ \widehat c_i=l_1,\ \widehat c_j=l_2}\widetilde A^{(1)}_{ij}}
{\#\{(i,j):1\le i,j\le n,\ i\ne j,\ \widehat c_i=l_1,\ \widehat c_j=l_2\}}.
\end{equation*}
If the denominator is zero, set $\widehat B^{\mathrm{raw}}_{l_1l_2}=1/2$. Clip $\widehat B^{\mathrm{raw}}_{l_1l_2}$ to $[0,1]$ for SSE, or to $[n^{-3},1-n^{-3}]$ for binomial deviance, to obtain $\widehat B_{l_1l_2}$. Set $\widehat M_{k,ij}=\widehat B_{\widehat c_i\widehat c_j}$.\;
\underline{\textbf{Validation}}\;
For $1\le i<j\le n$, compute $\widehat M^{(2)}_{k,ij}=g(\widehat M_{k,ij};A^{(1)}_{ij})$, and then evaluate
$\mathcal L^{\mathrm{SSE}}_k(\widehat{\mathbf M}^{(2)}_k,\mathbf A^{(2)})$ or
$\mathcal L^{\mathrm{Dev}}_k(\widehat{\mathbf M}^{(2)}_k,\mathbf A^{(2)})$.\;
}
\Return{$\widehat K=\operatorname*{arg\,min}_{1\le k\le K_{\max}}\mathcal L^{\mathrm{SSE}}_k(\widehat{\mathbf M}^{(2)}_k,\mathbf A^{(2)})$ or $\operatorname*{arg\,min}_{1\le k\le K_{\max}}\mathcal L^{\mathrm{Dev}}_k(\widehat{\mathbf M}^{(2)}_k,\mathbf A^{(2)})$.}\;
\end{algorithm}

The theoretical results for the SBM require the following assumption.

\begin{assumption}\label{ass:3}
Let $\mathbf M=\mathbf Z\mathbf B\mathbf Z^{\top}$ and $\mathbf B=\rho_n\mathbf B_0$, where $\mathbf B_0$ is a fixed $K\times K$ symmetric nonsingular matrix with entries in $[0,1]$, and $K$ is fixed. Write $G_l=\{i:c_i=l\}$ and $n_l=|G_l|$, and assume that there is a fixed $\gamma>0$ such that $\min_ln_l>\gamma n$.
\end{assumption}

Assumption~\ref{ass:3} requires that the number of communities and the block structure do not degenerate as $n$ grows and that the size of each community is proportional to $n$. These conditions coincide with Assumption 3 of \citet{LiLevinaZhu2020}, and \citet{ChenLei2018} imposed similar conditions.

In addition, the $k$-means step in spectral clustering needs to satisfy the following requirement.

\begin{definition}\label{def:km-approx}
For a candidate $k$, let $\widehat{\mathbf U}\in\mathbb{R}^{n\times k}$ contain the first $k$ orthonormal eigenvectors of $\widetilde{\mathbf A}^{(1)}$, ordered by decreasing absolute eigenvalue. Let $\widehat{\mathbf V}_{i\cdot}$ be the center assigned to node $i$ by the clustering procedure. If the center matrix $\widehat{\mathbf V}$ associated with the output labels satisfies
\begin{equation*}
\|\widehat{\mathbf U}-\widehat{\mathbf V}\|_F^2
\le C_{\mathrm{km}}
\min_{\mathbf V\in\mathbb{R}^{n\times k},\ \#\{\mathbf V_{i\cdot}:1\le i\le n\}\le k}
\|\widehat{\mathbf U}-\mathbf V\|_F^2,
\end{equation*}
and $C_{\mathrm{km}}\ge1$ does not vary with $n$, we call the clustering $C_{\mathrm{km}}$-approximate $k$-means.
\end{definition}

Definition~\ref{def:km-approx} is a requirement on the clustering algorithm, and $C_{\mathrm{km}}=1$ corresponds to the global optimum of the $k$-means objective. The SBM theory of \citet{LeiRinaldo2015} and \citet{LiLevinaZhu2020} rests on the same requirement.

We first show that Algorithm~\ref{alg:sbm} recovers the communities when the candidate value equals the true number of communities.

\begin{proposition}\label{prop:clustering}
Suppose that Assumption~\ref{ass:3} holds. Let $\widehat{\boldsymbol c}$ be the labels obtained by Algorithm~\ref{alg:sbm} using approximate $k$-means for the candidate value $K$. If $\lambda_n/\sqrt n\to\infty$, then, with probability tending to one, after a suitable permutation of the labels, the number of misclassified nodes $\ell_n:=\sum_{i=1}^n\mathbf1_{\{\widehat c_i\ne c_i\}}$ satisfies
\begin{equation*}
\ell_n\le C\frac{\rho_n+\varepsilon}{(1-2\varepsilon)^2\rho_n^2}=o(n),
\end{equation*}
where $C$ depends only on $K$, $\gamma$, $\mathbf B_0$, and the approximation factor $C_{\mathrm{km}}$.
\end{proposition}

Proposition~\ref{prop:clustering} shows that, at the true number of communities, the proportion of nodes misclassified by spectral clustering on the training network tends to zero. \citet{LeiRinaldo2015} obtained a misclassification bound of order $1/\rho_n$ for spectral clustering on the full network, and the bound in Proposition~\ref{prop:clustering} mirrors it.

Based on Proposition~\ref{prop:clustering}, the following theorem gives the theoretical guarantee for the number of communities selected.

\begin{theorem}\label{thm:sbm}
Suppose that Assumption~\ref{ass:3} holds. Let $\widehat K$ be the number of communities selected by Algorithm~\ref{alg:sbm} using approximate $k$-means and SSE. If $\lambda_n/\sqrt n\to\infty$, then the probability of underestimating the number of communities tends to zero:
\begin{equation*}
\mathbb{P}(\widehat K<K)\longrightarrow0.
\end{equation*}
If, in addition, all entries of $\mathbf B_0$ are strictly positive, the number of communities selected by Algorithm~\ref{alg:sbm} using binomial deviance satisfies the same conclusion.
\end{theorem}

Theorem~\ref{thm:sbm} shows that, under the same degree condition as in Theorem~\ref{thm:rdpg}, the probability that FCV underestimates the number of communities tends to zero. For binomial deviance, all entries of $\mathbf B_0$ are required to be strictly positive. Theorem 3 of \citet{LiLevinaZhu2020} imposes the same requirement for binomial deviance.

The DCSBM extends the SBM by giving each node its own degree parameter $\theta_i>0$, so that the connection probability matrix is $\mathbf M=\operatorname{diag}(\boldsymbol\theta)\mathbf Z\mathbf B\mathbf Z^{\top}\operatorname{diag}(\boldsymbol\theta)$ \citep{KarrerNewman2011}. When $\mathbf B$ is nonsingular, the rank of $\mathbf M$ is $K$, so the number of communities can be selected as a rank by Algorithm~\ref{alg:rdpg}. The following corollary justifies this approach, where $\mathbf1_n$ denotes the vector in $\mathbb{R}^n$ whose entries all equal one and $\operatorname{col}(\cdot)$ denotes the column space.

\begin{corollary}\label{cor:dcsbm}
Suppose that every community is nonempty, $\theta_i>0$, and $\mathbf B$ is a nonsingular $K\times K$ matrix. Let
$\mathbf M=\operatorname{diag}(\boldsymbol\theta)\mathbf Z\mathbf B\mathbf Z^{\top}\operatorname{diag}(\boldsymbol\theta)$.
Then the following conclusions hold.
\begin{enumerate}
\item[(a)] $\operatorname{rank}\{(1-2\varepsilon)\mathbf M+\varepsilon\mathbf1_n\mathbf1_n^{\top}\}=K+1\ \Longleftrightarrow\ \mathbf1_n\notin\operatorname{col}\{\operatorname{diag}(\boldsymbol\theta)\mathbf Z\}$. The condition on the right is equivalent to the existence of a community $G_l$ with nodes $i,j$ such that $\theta_i\ne\theta_j$.
\item[(b)] Suppose that $\mathbf B=\rho_n\mathbf B_0$, where $\mathbf B_0$ is a fixed real symmetric nonsingular matrix with nonnegative entries. Assume that there are fixed constants $\gamma>0$ and $0<c<C<\infty$ such that $n_l\ge\gamma n$, $c\le\theta_i\le C$, $C^2\max_{l_1,l_2}B_{0,l_1l_2}\le1$, and that $0\le M_{ij}\le1$ for all $i,j$. Let $\widehat K$ be the rank selected by Algorithm~\ref{alg:rdpg}. If $\lambda_n/\sqrt n\to\infty$, then the probability of underestimating the rank tends to zero:
\begin{equation*}
\mathbb{P}(\widehat K<K)\longrightarrow0.
\end{equation*}
\end{enumerate}
\end{corollary}

Corollary~\ref{cor:dcsbm}(a) shows that, when the degree parameters are not all equal within some community, the matrix $(1-2\varepsilon)\mathbf M+\varepsilon\mathbf1_n\mathbf1_n^{\top}$ has rank $K+1$. Algorithm~\ref{alg:rdpg} first debiases the training network and targets the rank of the connection probability matrix $\mathbf M$. Corollary~\ref{cor:dcsbm}(b) shows that, under the stated conditions, the probability of underestimation tends to zero when the number of communities is estimated by the rank selected by Algorithm~\ref{alg:rdpg}.

\subsection{Latent Eigenmodel}\label{sec:lem}

Latent space models form another widely used class of network models \citep{HoffRafteryHandcock2002,MaMaYuan2020}. We call a binary network model whose natural parameter matrix $\boldsymbol\Theta=\operatorname{logit}(\mathbf M)$ is symmetric and of low rank a latent eigenmodel \citep{MarrsFosdick2023}, where the logit function is applied entrywise. Its spectral decomposition is $\boldsymbol\Theta=\mathbf U\boldsymbol\Lambda\mathbf U^{\top}$. The eigenmodel proposed by \citet{Hoff2008} uses the same type of weighted inner product structure, but with a probit link. When $\boldsymbol\Theta$ is of low rank, $\mathbf M$ is generally not of low rank, so the truncated singular value decomposition of the debiased matrix in Section~\ref{sec:rdpg} cannot be used. The candidate model $C_k$ requires $\operatorname{rank}(\boldsymbol\Theta)\le k$, and the quantity to be selected is the rank $K=\operatorname{rank}(\boldsymbol\Theta)$, that is, the embedding dimension.

Let $h_\varepsilon(x)=\varepsilon+(1-2\varepsilon)\operatorname{logit}^{-1}(x)$. Then the connection probability of the training network is $h_\varepsilon(\Theta_{ij})$. For a fixed $\alpha>0$, the parameter space is
\begin{equation*}
\mathcal T_k=\{\boldsymbol\Theta'\in\mathbb{R}^{n\times n}:
\boldsymbol\Theta'=(\boldsymbol\Theta')^{\top},\
\operatorname{rank}(\boldsymbol\Theta')\le k,\
\|\boldsymbol\Theta'\|_\infty\le\alpha\},
\end{equation*}
where the diagonal entries are only parameters needed to complete the low-rank matrix and do not represent self-loops. We fit the candidate model $C_k$ by the maximum likelihood estimator on the training network,
\begin{equation}\label{eq:logit_mle}
\widehat{\boldsymbol\Theta}_k=\operatorname*{arg\,max}_{\boldsymbol\Theta'\in\mathcal T_k}
\sum_{1\le i<j\le n}\!\left[
A^{(1)}_{ij}\log h_\varepsilon(\Theta'_{ij})
+(1-A^{(1)}_{ij})\log\{1-h_\varepsilon(\Theta'_{ij})\}\right].
\end{equation}
Problem~\eqref{eq:logit_mle} is an optimization problem with a rank constraint. In practice, we develop a projected gradient ascent algorithm to solve it. The algorithm and the numerical results are given in the Supplementary Materials. Algorithm~\ref{alg:logit} gives the FCV procedure for the LEM.

\begin{algorithm}[!htbp]
\spacingset{1}
\caption{FCV algorithm for LEM.}\label{alg:logit}
\KwIn{Adjacency matrix $\mathbf A$, fission parameter $\varepsilon\in(0,1/2)$, largest candidate value $K_{\max}$, constraint bound $\alpha$, and loss $\mathcal L$ (SSE or Dev).}
\KwOut{$\widehat K$.}
For $1\le i<j\le n$, independently generate $W_{ij}\sim\operatorname{Bernoulli}(\varepsilon)$ and construct $A^{(1)}_{ij}=A_{ij}(1-W_{ij})+(1-A_{ij})W_{ij}$ and $A^{(2)}_{ij}=A_{ij}$. Symmetrize the matrices and set their diagonals to zero.\;
\For{$k=1,\ldots,K_{\max}$}{
\underline{\textbf{Training}}\;
On the feasible set
\begin{equation*}
\mathcal T_k=\{\boldsymbol\Theta'\in\mathbb{R}^{n\times n}:
\boldsymbol\Theta'=(\boldsymbol\Theta')^{\top},\
\operatorname{rank}(\boldsymbol\Theta')\le k,\
\|\boldsymbol\Theta'\|_\infty\le\alpha\},
\end{equation*}
obtain the maximum likelihood estimator
\begin{equation*}
\widehat{\boldsymbol\Theta}_k=\operatorname*{arg\,max}_{\boldsymbol\Theta'\in\mathcal T_k}
\sum_{1\le i<j\le n}\!\left[
A^{(1)}_{ij}\log h_\varepsilon(\Theta'_{ij})
+(1-A^{(1)}_{ij})\log\{1-h_\varepsilon(\Theta'_{ij})\}\right],
\end{equation*}
where $h_\varepsilon(x)=\varepsilon+(1-2\varepsilon)\operatorname{logit}^{-1}(x)$.\;
\underline{\textbf{Validation}}\;
For $1\le i<j\le n$, set $\widehat M_{k,ij}=\operatorname{logit}^{-1}(\widehat\Theta_{k,ij})$, compute $\widehat M^{(2)}_{k,ij}=g(\widehat M_{k,ij};A^{(1)}_{ij})$, and then evaluate
$\mathcal L^{\mathrm{SSE}}_k(\widehat{\mathbf M}^{(2)}_k,\mathbf A^{(2)})$ or
$\mathcal L^{\mathrm{Dev}}_k(\widehat{\mathbf M}^{(2)}_k,\mathbf A^{(2)})$.\;
}
\Return{$\widehat K=\operatorname*{arg\,min}_{1\le k\le K_{\max}}\mathcal L^{\mathrm{SSE}}_k(\widehat{\mathbf M}^{(2)}_k,\mathbf A^{(2)})$ or $\operatorname*{arg\,min}_{1\le k\le K_{\max}}\mathcal L^{\mathrm{Dev}}_k(\widehat{\mathbf M}^{(2)}_k,\mathbf A^{(2)})$.}\;
\end{algorithm}

We first give the estimation error of the maximizer of~\eqref{eq:logit_mle} at the true rank.

\begin{theorem}\label{thm:mle}
Let $\alpha>0$ be a fixed constant, and suppose that the true parameter satisfies $\boldsymbol\Theta\in\mathcal T_K$. Let $\widehat{\boldsymbol\Theta}_K$ be a global maximizer of~\eqref{eq:logit_mle} over $\mathcal T_K$. Then
\begin{equation*}
\frac{\|\widehat{\boldsymbol\Theta}_K-\boldsymbol\Theta\|_F^2}{n^2}
=O_p\!\left(\frac{K\log n}{n(1-2\varepsilon)^2}\right).
\end{equation*}
\end{theorem}

Theorem~\ref{thm:mle} shows that the normalized squared Frobenius error of the maximum likelihood estimator at the true rank tends to zero at the rate $K\log n/n$. \citet{Davenport2014} and \citet{ChenLiZhang2019} also bounded the normalized squared Frobenius error of constrained maximum likelihood estimators for binary matrix data.

The result on rank selection requires the following additional assumption.

\begin{assumption}\label{ass:6}
The matrix $\boldsymbol\Theta$ satisfies $\boldsymbol\Theta=\boldsymbol\Theta^{\top}$, $\operatorname{rank}(\boldsymbol\Theta)=K$, $\|\boldsymbol\Theta\|_\infty\le\alpha$, and $\sigma_K(\boldsymbol\Theta)\ge c_\Theta n$, where $\alpha,c_\Theta>0$ are fixed constants.
\end{assumption}

The entry bound keeps the connection probabilities in a fixed interval bounded away from $0$ and $1$, and \citet{Davenport2014} imposed a similar condition. The lower bound on the singular value is used to separate the true rank from smaller ranks.

Under Assumption~\ref{ass:6}, the rank selected by Algorithm~\ref{alg:logit} has the following guarantee.

\begin{theorem}\label{thm:logit}
Suppose that Assumption~\ref{ass:6} holds. Let $\widehat K$ be the rank selected by Algorithm~\ref{alg:logit} using either SSE or binomial deviance. For both losses, the probability of underestimating the rank tends to zero:
\begin{equation*}
\mathbb{P}(\widehat K<K)\longrightarrow0.
\end{equation*}
\end{theorem}

Theorem~\ref{thm:logit} shows that, for both losses, the probability that FCV underestimates the rank of $\boldsymbol\Theta$ tends to zero.
\section{Simulation Studies}\label{sec:simulation}

We use simulated examples to evaluate the performance of FCV and to compare it with other methods.

\subsection{Setup}\label{sec:sim-setup}

Each example first specifies the connection probability matrix $\mathbf M$. Given $\mathbf M$, we generate $A_{ij}\sim\operatorname{Bernoulli}(M_{ij})$ independently for $i<j$ and set $A_{ji}=A_{ij}$ and $A_{ii}=0$. We compare FCV with ECV \citep{LiLevinaZhu2020} and NCV \citep{ChenLei2018}. The former splits the data by node pairs, and the latter splits the data by nodes. For ECV, the first step is to complete the training adjacency matrix by filling the missing entries with zeros and rescaling, and the candidate models are then fitted to the completed matrix \citep{LiLevinaZhu2020}. NCV is computed with the function \texttt{NCV.select} in the R package \texttt{randnet}.

For each network, FCV performs five independent fissions, selects one $k$ from each fission, and takes the mode of the five selections, with ties broken in favor of the smallest $k$. ECV uses five independent holdout sets, each consisting of 10\% of the node pairs, and also takes the mode. NCV is used only for the SBM, with one random split of the nodes into three folds. The loss is SSE or binomial deviance.

For each setting, we generate 200 networks, and all methods are applied to the same networks. We report the percentages of networks with correct selection ($\widehat K=K$), overestimation ($\widehat K>K$), and underestimation ($\widehat K<K$), and we refer to the percentage of correct selection as the accuracy. We also report the mean of $\widehat K-K$ over the networks with overestimation and the mean of $K-\widehat K$ over the networks with underestimation. When no error occurs in one direction, the corresponding mean is recorded as 0.00.

\subsection{Community Number Selection for the Stochastic Block Model}\label{sec:sim-sbm}

\begin{example}\label{ex:sbm-balanced}
Consider an SBM with equal community membership probabilities. The community labels $c_i$ of the nodes are drawn independently with $\mathbb{P}(c_i=l)=\pi_l=1/K$ for $l=1,\ldots,K$. The connection probability between two nodes in different communities is $\beta$ times that between two nodes in the same community, and the target mean degree is $\lambda$. We take $\lambda=200$, $\beta=0.2$, $n\in\{800,1{,}000,1{,}500\}$, and $K\in\{5,10,15\}$. FCV uses $\varepsilon=0.05$.
\end{example}

\begin{example}\label{ex:sbm-unbalanced}
In Example~\ref{ex:sbm-balanced}, we change the community membership probabilities to $\pi_l\propto l^{t}$ with $t=\log 3/\log K$ and keep all other settings unchanged. In this case, $\pi_K/\pi_1=3$, so the expected size of the largest community is three times that of the smallest.
\end{example}

The candidate numbers of communities are $k=1,\ldots,20$, and each of the three methods makes its selection under SSE and under binomial deviance separately.

\begin{table}[!htbp]
  \centering
  \caption{Selection of the number of communities in a balanced stochastic block model (Example~\ref{ex:sbm-balanced}).
    Each setting uses 200 networks with community membership probabilities $1/K$ ($t=0$), target mean degree
    $\lambda=200$, ratio $\beta=0.2$ of the connection probabilities between and within communities, and fission parameter $\varepsilon=0.05$.}
  \label{tab:sbm-balanced}
  \begingroup
  \FCVtablesetupwide
  \setlength{\tabcolsep}{1.35pt}
  \begin{tabular*}{\linewidth}{@{\extracolsep{\fill}}rrcccccc@{}}
    \toprule
     & & \multicolumn{3}{c}{SSE} & \multicolumn{3}{c}{Dev} \\
    \cmidrule(lr){3-5}\cmidrule(l){6-8}
     & & FCV & ECV & NCV & FCV & ECV & NCV \\
    \cmidrule(l){3-8}
    $n$ & $K$ & \FCVpanel{6}{\FCVfreq} \\
    \midrule
    800 & 5 & $100.00\,(0.00\vert0.00)$ & $99.00\,(1.00\vert0.00)$ & $97.50\,(2.50\vert0.00)$ & $100.00\,(0.00\vert0.00)$ & $99.00\,(1.00\vert0.00)$ & $97.00\,(3.00\vert0.00)$ \\
     & 10 & $99.50\,(0.50\vert0.00)$ & $85.50\,(14.50\vert0.00)$ & $86.50\,(13.50\vert0.00)$ & $99.50\,(0.50\vert0.00)$ & $86.00\,(14.00\vert0.00)$ & $89.00\,(11.00\vert0.00)$ \\
     & 15 & $99.00\,(1.00\vert0.00)$ & $72.50\,(27.50\vert0.00)$ & $83.00\,(17.00\vert0.00)$ & $99.00\,(1.00\vert0.00)$ & $78.00\,(22.00\vert0.00)$ & $81.50\,(18.50\vert0.00)$ \\
    \FCVgroupgap
    1,000 & 5 & $100.00\,(0.00\vert0.00)$ & $99.50\,(0.50\vert0.00)$ & $98.00\,(2.00\vert0.00)$ & $100.00\,(0.00\vert0.00)$ & $99.50\,(0.50\vert0.00)$ & $98.00\,(2.00\vert0.00)$ \\
     & 10 & $97.50\,(2.50\vert0.00)$ & $96.00\,(4.00\vert0.00)$ & $91.50\,(8.50\vert0.00)$ & $99.50\,(0.50\vert0.00)$ & $97.00\,(3.00\vert0.00)$ & $93.50\,(6.50\vert0.00)$ \\
     & 15 & $93.00\,(7.00\vert0.00)$ & $61.50\,(38.50\vert0.00)$ & $43.00\,(57.00\vert0.00)$ & $94.50\,(5.50\vert0.00)$ & $60.50\,(39.50\vert0.00)$ & $42.50\,(57.50\vert0.00)$ \\
    \FCVgroupgap
    1,500 & 5 & $100.00\,(0.00\vert0.00)$ & $100.00\,(0.00\vert0.00)$ & $97.50\,(2.50\vert0.00)$ & $100.00\,(0.00\vert0.00)$ & $100.00\,(0.00\vert0.00)$ & $97.00\,(3.00\vert0.00)$ \\
     & 10 & $99.00\,(1.00\vert0.00)$ & $95.50\,(4.50\vert0.00)$ & $76.00\,(24.00\vert0.00)$ & $100.00\,(0.00\vert0.00)$ & $97.00\,(3.00\vert0.00)$ & $79.50\,(20.50\vert0.00)$ \\
     & 15 & $80.50\,(19.50\vert0.00)$ & $43.00\,(57.00\vert0.00)$ & $13.00\,(87.00\vert0.00)$ & $81.50\,(18.50\vert0.00)$ & $46.00\,(54.00\vert0.00)$ & $14.50\,(85.50\vert0.00)$ \\
    \cmidrule(l){3-8}
    $n$ & $K$ & \FCVpanel{6}{\FCVmean{communities}} \\
    \midrule
    800 & 5 & $0.00\vert0.00$ & $1.00\vert0.00$ & $1.00\vert0.00$ & $0.00\vert0.00$ & $1.00\vert0.00$ & $1.00\vert0.00$ \\
     & 10 & $1.00\vert0.00$ & $1.59\vert0.00$ & $1.44\vert0.00$ & $1.00\vert0.00$ & $1.36\vert0.00$ & $1.32\vert0.00$ \\
     & 15 & $1.00\vert0.00$ & $1.45\vert0.00$ & $1.41\vert0.00$ & $1.00\vert0.00$ & $1.36\vert0.00$ & $1.35\vert0.00$ \\
    \FCVgroupgap
    1,000 & 5 & $0.00\vert0.00$ & $1.00\vert0.00$ & $1.00\vert0.00$ & $0.00\vert0.00$ & $1.00\vert0.00$ & $1.00\vert0.00$ \\
     & 10 & $1.00\vert0.00$ & $1.00\vert0.00$ & $1.29\vert0.00$ & $1.00\vert0.00$ & $1.17\vert0.00$ & $1.08\vert0.00$ \\
     & 15 & $1.00\vert0.00$ & $1.19\vert0.00$ & $1.25\vert0.00$ & $1.00\vert0.00$ & $1.20\vert0.00$ & $1.28\vert0.00$ \\
    \FCVgroupgap
    1,500 & 5 & $0.00\vert0.00$ & $0.00\vert0.00$ & $1.00\vert0.00$ & $0.00\vert0.00$ & $0.00\vert0.00$ & $1.17\vert0.00$ \\
     & 10 & $1.00\vert0.00$ & $1.11\vert0.00$ & $1.15\vert0.00$ & $0.00\vert0.00$ & $1.00\vert0.00$ & $1.10\vert0.00$ \\
     & 15 & $1.00\vert0.00$ & $1.17\vert0.00$ & $1.47\vert0.00$ & $1.00\vert0.00$ & $1.17\vert0.00$ & $1.39\vert0.00$ \\
    \bottomrule
  \end{tabular*}
  \endgroup
\end{table}

Table~\ref{tab:sbm-balanced} reports the results for Example~\ref{ex:sbm-balanced}. When $K=5$, the accuracy of each of the three methods is at least 97.00\%. As $K$ increases, the accuracy of ECV and NCV decreases substantially, whereas that of FCV decreases less. Under SSE with $K=15$, the accuracy of FCV is 99.00\%, 93.00\%, and 80.50\% for $n=800$, 1,000, and 1,500, markedly higher than that of ECV and NCV. All errors in Table~\ref{tab:sbm-balanced} are overestimation. When FCV overestimates, it always selects exactly one extra community, whereas ECV and NCV select 1.00 to 1.59 extra communities on average when they overestimate. The results under binomial deviance are close to those under SSE.

\begin{table}[!htbp]
  \centering
  \caption{Selection of the number of communities in an unbalanced stochastic block model (Example~\ref{ex:sbm-unbalanced}).
    Community $l$ has membership probability $\pi_l\propto l^t$, with $t=\log 3/\log K$ so that $\pi_K/\pi_1=3$.
    Each setting uses 200 networks with $\lambda=200$, $\beta=0.2$, and $\varepsilon=0.05$.}
  \label{tab:sbm-unbalanced}
  \begingroup
  \FCVtablesetupwide
  \setlength{\tabcolsep}{1.35pt}
  \begin{tabular*}{\linewidth}{@{\extracolsep{\fill}}rrcccccc@{}}
    \toprule
     & & \multicolumn{3}{c}{SSE} & \multicolumn{3}{c}{Dev} \\
    \cmidrule(lr){3-5}\cmidrule(l){6-8}
     & & FCV & ECV & NCV & FCV & ECV & NCV \\
    \cmidrule(l){3-8}
    $n$ & $K$ & \FCVpanel{6}{\FCVfreq} \\
    \midrule
    800 & 5 & $100.00\,(0.00\vert0.00)$ & $100.00\,(0.00\vert0.00)$ & $99.00\,(1.00\vert0.00)$ & $100.00\,(0.00\vert0.00)$ & $100.00\,(0.00\vert0.00)$ & $99.00\,(1.00\vert0.00)$ \\
     & 10 & $100.00\,(0.00\vert0.00)$ & $91.50\,(8.50\vert0.00)$ & $87.50\,(12.50\vert0.00)$ & $100.00\,(0.00\vert0.00)$ & $91.50\,(8.50\vert0.00)$ & $88.00\,(12.00\vert0.00)$ \\
     & 15 & $90.50\,(7.00\vert2.50)$ & $63.00\,(36.00\vert1.00)$ & $63.00\,(37.00\vert0.00)$ & $90.00\,(7.50\vert2.50)$ & $65.00\,(34.00\vert1.00)$ & $64.00\,(36.00\vert0.00)$ \\
    \FCVgroupgap
    1,000 & 5 & $100.00\,(0.00\vert0.00)$ & $100.00\,(0.00\vert0.00)$ & $99.00\,(1.00\vert0.00)$ & $100.00\,(0.00\vert0.00)$ & $100.00\,(0.00\vert0.00)$ & $98.50\,(1.50\vert0.00)$ \\
     & 10 & $99.50\,(0.50\vert0.00)$ & $93.00\,(7.00\vert0.00)$ & $86.00\,(14.00\vert0.00)$ & $100.00\,(0.00\vert0.00)$ & $94.00\,(6.00\vert0.00)$ & $86.00\,(14.00\vert0.00)$ \\
     & 15 & $81.50\,(17.50\vert1.00)$ & $64.00\,(35.50\vert0.50)$ & $46.50\,(53.50\vert0.00)$ & $85.50\,(14.00\vert0.50)$ & $65.50\,(34.00\vert0.50)$ & $46.00\,(54.00\vert0.00)$ \\
    \FCVgroupgap
    1,500 & 5 & $100.00\,(0.00\vert0.00)$ & $100.00\,(0.00\vert0.00)$ & $99.00\,(1.00\vert0.00)$ & $100.00\,(0.00\vert0.00)$ & $100.00\,(0.00\vert0.00)$ & $99.00\,(1.00\vert0.00)$ \\
     & 10 & $100.00\,(0.00\vert0.00)$ & $98.00\,(2.00\vert0.00)$ & $86.50\,(13.50\vert0.00)$ & $100.00\,(0.00\vert0.00)$ & $97.50\,(2.50\vert0.00)$ & $87.00\,(13.00\vert0.00)$ \\
     & 15 & $73.50\,(23.00\vert3.50)$ & $55.00\,(45.00\vert0.00)$ & $21.50\,(78.50\vert0.00)$ & $70.00\,(27.00\vert3.00)$ & $55.50\,(44.50\vert0.00)$ & $24.00\,(76.00\vert0.00)$ \\
    \cmidrule(l){3-8}
    $n$ & $K$ & \FCVpanel{6}{\FCVmean{communities}} \\
    \midrule
    800 & 5 & $0.00\vert0.00$ & $0.00\vert0.00$ & $1.00\vert0.00$ & $0.00\vert0.00$ & $0.00\vert0.00$ & $1.00\vert0.00$ \\
     & 10 & $0.00\vert0.00$ & $1.47\vert0.00$ & $1.28\vert0.00$ & $0.00\vert0.00$ & $1.29\vert0.00$ & $1.29\vert0.00$ \\
     & 15 & $1.00\vert1.00$ & $1.47\vert1.00$ & $1.50\vert0.00$ & $1.27\vert1.00$ & $1.41\vert1.00$ & $1.46\vert0.00$ \\
    \FCVgroupgap
    1,000 & 5 & $0.00\vert0.00$ & $0.00\vert0.00$ & $1.00\vert0.00$ & $0.00\vert0.00$ & $0.00\vert0.00$ & $1.00\vert0.00$ \\
     & 10 & $1.00\vert0.00$ & $1.07\vert0.00$ & $1.36\vert0.00$ & $0.00\vert0.00$ & $1.08\vert0.00$ & $1.32\vert0.00$ \\
     & 15 & $1.14\vert1.00$ & $1.37\vert1.00$ & $1.41\vert0.00$ & $1.39\vert1.00$ & $1.51\vert1.00$ & $1.36\vert0.00$ \\
    \FCVgroupgap
    1,500 & 5 & $0.00\vert0.00$ & $0.00\vert0.00$ & $1.00\vert0.00$ & $0.00\vert0.00$ & $0.00\vert0.00$ & $1.00\vert0.00$ \\
     & 10 & $0.00\vert0.00$ & $1.00\vert0.00$ & $1.15\vert0.00$ & $0.00\vert0.00$ & $1.00\vert0.00$ & $1.42\vert0.00$ \\
     & 15 & $1.20\vert1.00$ & $1.18\vert0.00$ & $1.87\vert0.00$ & $1.43\vert1.00$ & $1.17\vert0.00$ & $1.80\vert0.00$ \\
    \bottomrule
  \end{tabular*}
  \endgroup
\end{table}

Table~\ref{tab:sbm-unbalanced} reports the results for Example~\ref{ex:sbm-unbalanced}. In every cell of Tables~\ref{tab:sbm-balanced} and~\ref{tab:sbm-unbalanced}, FCV matches or beats ECV and NCV in accuracy. When $K=5$ or $K=10$, the accuracy of FCV in Example~\ref{ex:sbm-unbalanced} is at least 99.50\%. When $K=15$, under SSE, the accuracy of FCV at the three values of $n$ is 90.50\%, 81.50\%, and 73.50\%, which is lower than in Example~\ref{ex:sbm-balanced}. The accuracy of ECV is 63.00\%, 64.00\%, and 55.00\%, and that of NCV is 63.00\%, 46.50\%, and 21.50\%.

\begin{table}[!htbp]
  \centering
  \caption{Agreement of repeated splits in Example~\ref{ex:sbm-balanced}. In each cell, the first entry is the percentage of networks on which the five selections are identical, and the entry in parentheses is the percentage of single splits that give the correct selection.}
  \label{tab:sbm-consistency}
  \begingroup
  \FCVtablesetup
  \setlength{\tabcolsep}{10pt}
  \begin{tabular}{@{}rrcccc@{}}
    \toprule
     & & \multicolumn{2}{c}{SSE} & \multicolumn{2}{c}{Dev} \\
    \cmidrule(lr){3-4}\cmidrule(l){5-6}
     & & FCV & ECV & FCV & ECV \\
    \cmidrule(l){3-6}
    $n$ & $K$ & \FCVpanel{4}{Five identical selections (correct selections from single splits)} \\
    \midrule
    800 & 5 & $74.50\,(94.20)$ & $46.00\,(85.40)$ & $85.50\,(96.70)$ & $50.50\,(86.60)$ \\
     & 10 & $55.50\,(88.90)$ & $5.00\,(54.90)$ & $64.50\,(91.60)$ & $6.00\,(56.90)$ \\
     & 15 & $44.00\,(85.20)$ & $2.00\,(44.90)$ & $44.00\,(85.70)$ & $3.00\,(48.00)$ \\
    \FCVgroupgap
    1,000 & 5 & $81.50\,(96.00)$ & $65.50\,(91.90)$ & $94.50\,(98.90)$ & $69.00\,(92.50)$ \\
     & 10 & $54.50\,(88.00)$ & $14.50\,(70.50)$ & $71.00\,(93.20)$ & $16.00\,(72.20)$ \\
     & 15 & $22.00\,(73.60)$ & $3.00\,(42.30)$ & $25.00\,(75.60)$ & $4.00\,(41.30)$ \\
    \FCVgroupgap
    1,500 & 5 & $94.00\,(98.80)$ & $88.50\,(97.60)$ & $97.50\,(99.50)$ & $87.50\,(97.30)$ \\
     & 10 & $58.00\,(90.00)$ & $32.00\,(79.90)$ & $74.50\,(94.70)$ & $37.00\,(81.60)$ \\
     & 15 & $10.00\,(61.90)$ & $1.00\,(30.40)$ & $11.50\,(63.40)$ & $1.00\,(33.00)$ \\
    \bottomrule
  \end{tabular}
  \endgroup
\end{table}

Table~\ref{tab:sbm-consistency} compares the agreement among the selections obtained from repeated splits of the same network. FCV performs five fissions and ECV uses five holdout sets, so each method gives five selections. In all 9 settings and under both losses, the percentage of networks on which the five selections are identical is higher for FCV than for ECV, and the percentage of single splits that give the correct selection is also higher. The gap in the latter percentage widens as the number of communities increases. FCV splits information, and this split is continuous, in the sense that the information in every node pair is divided between training and validation. ECV splits by node pairs, so every node pair is used entirely for training or entirely for validation. When the node pairs carry different amounts of information, especially when a handful of nodes carry outlying information, the result of ECV depends on the particular split \citep{Leiner2025}. As a result, the selection from a single split is already fairly stable for FCV, whereas ECV relies more on voting over repeated splits.

In addition to zero filling, \citet{LiLevinaZhu2020} also suggested low-rank completion. The two perform similarly, and the former is cheaper to compute. Table~\ref{tab:sbm-time} compares the computing time per network of FCV and of these two versions of ECV in Example~\ref{ex:sbm-balanced} with $K=10$, where $n$ takes the values 800, 1,000, 1,200, and 1,500. The reported time is the elapsed time to complete all five splits of one method. The programs were run on a MacBook Air with an Apple M3 chip, 16 GB of memory, and a 512 GB disk. The mean time of FCV is between 2.92 seconds and 7.61 seconds, which is 18\% to 27\% less than that of ECV with zero filling (4.02 seconds to 9.33 seconds) and about one eighth of that of ECV with low-rank completion (22.61 seconds to 60.19 seconds).

\begin{table}[!htbp]
  \centering
  \caption{Mean time (standard deviation) in seconds per network for the balanced model
    (Example~\ref{ex:sbm-balanced} with $K=10$). For each of the 200 networks at each $n$,
    timing starts after network generation and covers five splits in a single process.}
  \label{tab:sbm-time}
  \begingroup
  \FCVtablesetup
  \setlength{\tabcolsep}{12pt}
  \begin{tabular}{@{}rccc@{}}
    \toprule
    $n$ & FCV & ECV (zero filling) & ECV (low-rank completion) \\
    \midrule
    800 & $2.92\,(0.26)$ & $4.02\,(0.52)$ & $22.61\,(3.07)$ \\
    1,000 & $3.90\,(0.06)$ & $5.02\,(0.15)$ & $30.19\,(1.12)$ \\
    1,200 & $5.27\,(0.09)$ & $6.72\,(0.18)$ & $41.84\,(1.49)$ \\
    1,500 & $7.61\,(0.11)$ & $9.33\,(0.20)$ & $60.19\,(1.94)$ \\
    \bottomrule
  \end{tabular}
  \endgroup
\end{table}

We also investigated the effects of varying $\lambda$, $\beta$, and $\varepsilon$. Owing to space limitations, these results are given in the Supplementary Materials.

\subsection{Rank Selection for the Random Dot Product Graph}\label{sec:sim-rdpg}

Following \citet{ZhangLevinaZhu2017}, \citet{SmithAstaCalder2019}, and \citet{MiaoLi2023}, we consider the following two settings for the RDPG.

\begin{example}\label{ex:rdpg-core}
Consider an RDPG with a core--periphery structure. Let $n=1{,}000$, where the first 240 nodes form the core and the remaining 760 nodes form the periphery. If at least one of the two nodes is in the periphery, then $M_{ij}=p_0$. If both nodes are in the core, then $M_{ij}=p_1+\delta v_iv_j$. Let $p_0=0.6$ and $p_1=0.8$, and let $\delta$ be the signal strength. The core nodes are divided into 120 pairs. For each pair, a number is drawn independently from $U(0.6,0.8)$, and the values of $v_i$ for the two nodes are this number and its negative. For the periphery nodes, $v_i=0$. It follows that $\mathbf M=\mathbf X\mathbf X^{\top}$, where the $i$th row of $\mathbf X$ is $(\sqrt{p_0},\ \sqrt{p_1-p_0}\,\mathbf 1_{\{i\le 240\}},\ \sqrt{\delta}\,v_i)$, and the rank of $\mathbf M$ is 3. We take $\delta\in\{0.15,0.20,0.25\}$. FCV uses $\varepsilon=0.05$.
\end{example}

\begin{example}\label{ex:rdpg-circle}
Consider an RDPG with a circular structure. Let $n=1{,}000$ and $M_{ij}=p_0+\delta r_ir_j\cos(\omega_i-\omega_j)$, where $p_0=0.9$, the angles are $\omega_i\sim U(0,2\pi)$, the radii are $r_i\sim U(0.2,0.3)$, and all $\omega_i$ and $r_i$ are mutually independent. The $i$th row of $\mathbf X$ is $(\sqrt{p_0},\ \sqrt{\delta}\,r_i\cos\omega_i,\ \sqrt{\delta}\,r_i\sin\omega_i)$, and the rank of $\mathbf M=\mathbf X\mathbf X^{\top}$ is 3. We take $\delta\in\{0.70,0.75,0.80\}$. FCV uses $\varepsilon=0.05$.
\end{example}

NCV is not applicable to the RDPG, so we compare only ECV and FCV. Both methods use only SSE, and the candidate ranks are $k=1,\ldots,8$.

\begin{table}[!htbp]
  \centering
  \caption{Selection of the rank of the connection probability matrix in random dot product graphs
    (Examples~\ref{ex:rdpg-core} and~\ref{ex:rdpg-circle}). For each model and signal strength $\delta$, both methods use
    the same 200 networks with $n=1{,}000$ nodes and true rank $K=3$. FCV uses the fission parameter
    $\varepsilon=0.05$ and ECV uses zero filling with a 10\% holdout.}
  \label{tab:rdpg}
  \begingroup
  \FCVtablesetup
  \setlength{\tabcolsep}{6pt}
  \begin{tabular}{@{}lr*{2}{>{\centering\arraybackslash}p{42mm}}@{}}
    \toprule
     & & \multicolumn{2}{c}{SSE} \\
    \cmidrule(l){3-4}
     & & FCV & ECV \\
    \cmidrule(l){3-4}
     & $\delta$ & \FCVpanel{2}{\FCVfreq} \\
    \midrule
    Core--periphery & 0.15 & $0.00\,(0.00\vert100.00)$ & $0.00\,(0.00\vert100.00)$ \\
     & 0.20 & $58.00\,(0.00\vert42.00)$ & $0.00\,(0.00\vert100.00)$ \\
     & 0.25 & $100.00\,(0.00\vert0.00)$ & $39.00\,(0.00\vert61.00)$ \\
    \FCVgroupgap
    Circular & 0.70 & $3.00\,(0.00\vert97.00)$ & $0.00\,(0.00\vert100.00)$ \\
     & 0.75 & $70.00\,(0.00\vert30.00)$ & $13.00\,(0.00\vert87.00)$ \\
     & 0.80 & $99.50\,(0.00\vert0.50)$ & $77.50\,(0.00\vert22.50)$ \\
    \cmidrule(l){3-4}
     & $\delta$ & \FCVpanel{2}{\FCVmean{dimensions}} \\
    \midrule
    Core--periphery & 0.15 & $0.00\vert1.00$ & $0.00\vert1.00$ \\
     & 0.20 & $0.00\vert1.00$ & $0.00\vert1.00$ \\
     & 0.25 & $0.00\vert0.00$ & $0.00\vert1.00$ \\
    \FCVgroupgap
    Circular & 0.70 & $0.00\vert1.39$ & $0.00\vert1.91$ \\
     & 0.75 & $0.00\vert1.02$ & $0.00\vert1.42$ \\
     & 0.80 & $0.00\vert1.00$ & $0.00\vert1.13$ \\
    \bottomrule
  \end{tabular}
  \endgroup
\end{table}

Table~\ref{tab:rdpg} reports the results for the two examples. All errors of both methods are underestimation. In Example~\ref{ex:rdpg-core}, when $\delta=0.15$, both methods select 2 on all 200 networks. When $\delta=0.20$, the accuracy of FCV is 58.00\%, whereas ECV still selects 2 on all networks. When $\delta=0.25$, FCV selects the correct rank on all networks, and the accuracy of ECV is 39.00\%. In Example~\ref{ex:rdpg-circle}, when $\delta$ is 0.70, 0.75, and 0.80, the accuracy of FCV is 3.00\%, 70.00\%, and 99.50\%, and that of ECV is 0.00\%, 13.00\%, and 77.50\%. FCV has the higher accuracy in five of the 6 settings. In the remaining setting, $\delta=0.15$ in Example~\ref{ex:rdpg-core}, neither method selects the correct rank on any network.

The Supplementary Materials compare the rank selection results for the LEM and examine the estimation error of $\boldsymbol\Theta$.

\section{Real Data Analysis}\label{sec:realdata}

The SocioPatterns high school contact data record the face-to-face contacts among the students of 9 classes in a high school in Marseille, France, during five school days in December 2013, at a temporal resolution of 20 seconds \citep{Mastrandrea2015}. These classes had 379 students, of whom 329 are listed in the public metadata file and 327 appear in at least one contact record. We connect two students by an edge if they had any contact, and these 327 students form a connected network with 5,818 edges.

\begin{figure}[!htbp]
  \centering
  \includegraphics[width=0.53\linewidth]{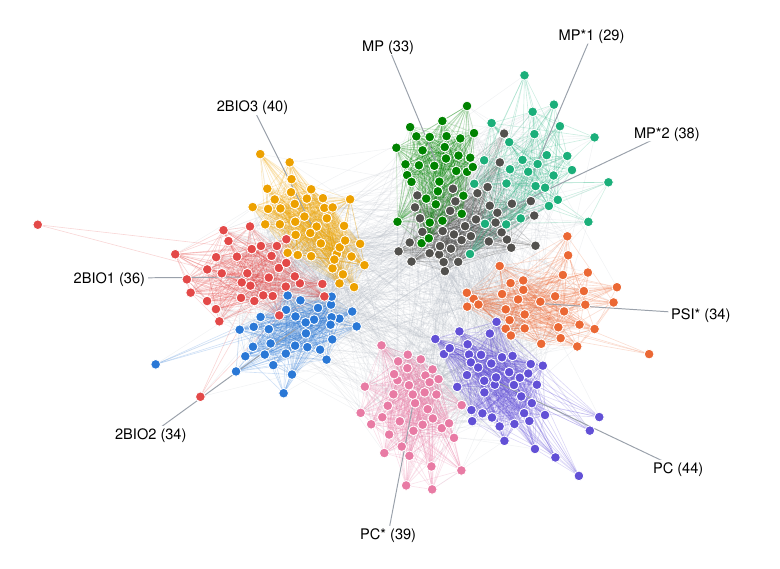}\hfill
  \includegraphics[width=0.455\linewidth]{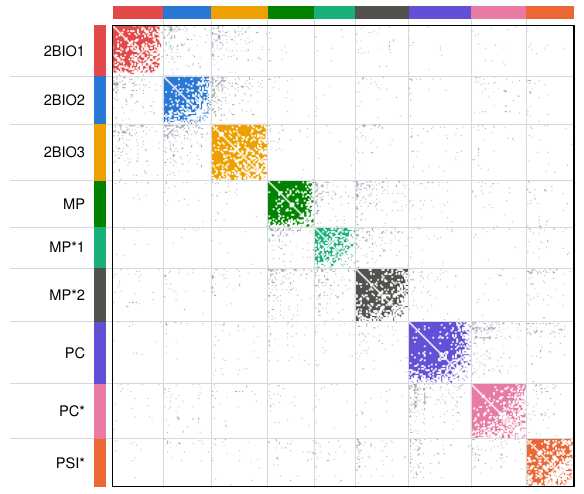}
  \caption{The high school contact network. In the left panel, each point is a student and each line indicates that the two students had contact. The points are colored by class, with the class size in parentheses. The right panel is the contact matrix ordered by class. Contacts between two students in the same class are shown in the color of that class, and contacts between two students in different classes are shown in gray.}
  \label{fig:school-network}
\end{figure}

The left panel of Figure~\ref{fig:school-network} shows this network, colored by class, and the right panel shows the contact matrix ordered by class. The contact density among students in the same class is between 0.52 and 0.77. Each of the 9 classes forms a cluster in the network, so the number of classes, 9, is a natural reference for the number of communities.

FCV, ECV, and NCV all fit the SBM, with candidate numbers of communities $k=1,\ldots,20$ and the SSE loss. FCV uses $\varepsilon=0.05$. In each round, it performs five fissions, selects one $k$ from each fission, and takes the mode, with ties broken in favor of the smallest $k$. In each round, ECV uses five holdout sets, each consisting of 10\% of the node pairs, fills the entries that are held out with zeros, and also takes the mode. NCV uses one split into three folds in each round. The whole procedure is repeated for 20 rounds. Once a method gives the number of communities $\widehat K$, we take the eigenvectors of the adjacency matrix that correspond to the $\widehat K$ eigenvalues largest in absolute value and apply $k$-means clustering to them, where the $k$-means solution is the one with the smallest objective value among 100 random initial values. We measure the agreement between the resulting partition and the classes by the adjusted Rand index \citep[ARI;][]{HubertArabie1985}. The ARI is 1 when the two are identical, and its expectation is 0 when the partition is unrelated to the classes.

\begin{table}[!htbp]
  \centering
  \caption{The number of communities $\widehat K$ selected most often over 20 rounds by each of the three methods on the high school contact network, the number of rounds in which it is selected, and the adjusted Rand index (ARI) between the partition at this number of communities and the classes, together with the number of correctly assigned students (out of 327).}
  \label{tab:school-choice}
  \begingroup
  \FCVtablesetup
  \setlength{\tabcolsep}{10pt}
  \begin{tabular}{@{}lcccc@{}}
    \toprule
     & $\widehat K$ & Number of rounds & ARI & Correctly assigned students \\
    \midrule
    FCV & 9 & 17 & 0.985 & 325 \\
    ECV & 10 & 7 & 0.958 & 312 \\
    NCV & 11 & 9 & 0.944 & 308 \\
    \bottomrule
  \end{tabular}
  \endgroup
\end{table}

Table~\ref{tab:school-choice} reports the results of the 20 rounds. FCV selects 9 in 17 rounds, which equals the number of classes. The most frequent selection of ECV is 10 (7 rounds), followed by 12 (6 rounds) and 11 (4 rounds), and ECV selects 9 in only one round. The most frequent selection of NCV is 11 (9 rounds), and NCV does not select 9 in any round. Under binomial deviance, the numbers of communities selected by the three methods show a similar pattern, and the results are given in the Supplementary Materials.

\begin{figure}[!htbp]
  \centering
  \includegraphics[width=\linewidth]{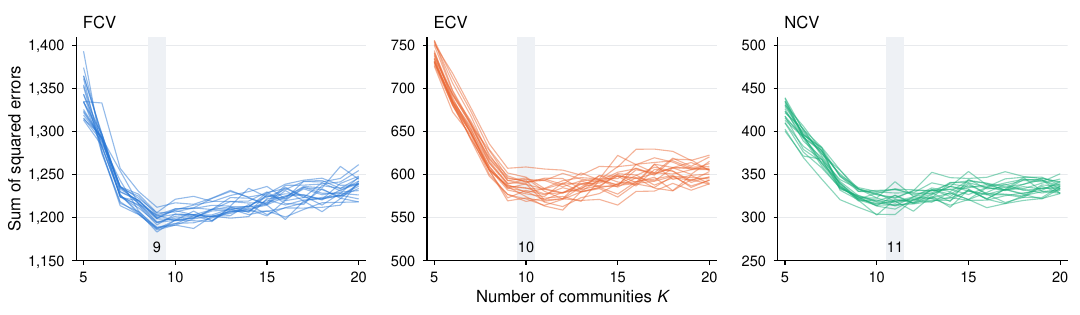}
  \caption{Loss curves of the three methods over 20 rounds. Each curve is one round. For FCV and ECV, each curve is the average of the five losses in that round, and for NCV it is the loss from the single split into three folds in that round. The gray vertical band and the number mark the number of communities selected most often by each method over the 20 rounds.}
  \label{fig:school-loss}
\end{figure}

Figure~\ref{fig:school-loss} plots the loss curves of all rounds. Each curve is one round, and for FCV and ECV each curve is the average of the five losses in that round. Of the 20 curves of FCV, 18 attain their minimum at $k=9$. Averaged over the 20 rounds, the loss of FCV decreases by 19 from $k=8$ to $k=9$ and increases by 42 from $k=9$ to $k=20$. The curves of ECV and NCV are relatively flat near their minima. The average loss of ECV varies by less than 8 between $k=9$ and $k=13$, and that of NCV by less than 3 between $k=10$ and $k=12$.

\begin{figure}[!htbp]
  \centering
  \includegraphics[width=\linewidth]{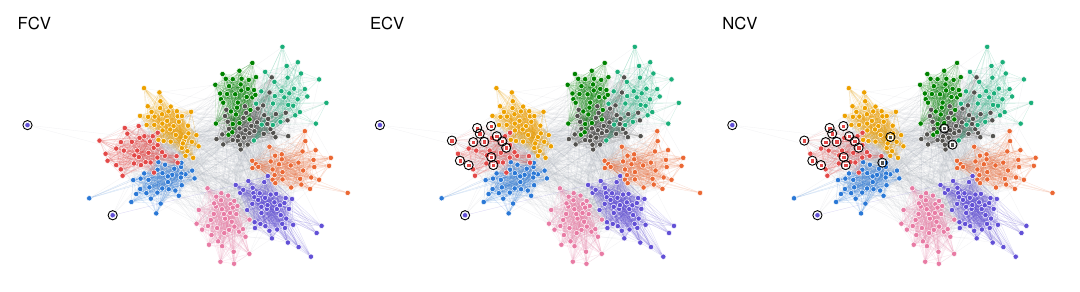}
  \caption{Partitions of the three methods at their most often selected numbers of communities. Each community is shown in the color of the class that has the most students in it. Black circles mark the students who are not assigned to the community corresponding to their own class.}
  \label{fig:school-partition}
\end{figure}

Figure~\ref{fig:school-partition} shows the partition of each of the three methods at its most often selected number of communities, with the same layout as in Figure~\ref{fig:school-network}. The 9 communities of FCV correspond one to one to the 9 classes. Of the 327 students, 325 are assigned to the community corresponding to their own class, and the ARI is 0.985. With the 10 communities of ECV, class 2BIO1 is split into two communities of 21 and 13 students, and its remaining two students are in the community dominated by class PC. The ARI is 0.958. With the 11 communities of NCV, there is in addition a community of four students from three classes, and the ARI is 0.944. The contact matrices ordered by community under the three partitions are shown in Figure~\suppref{fig:school-adjacency} of the Supplementary Materials.

We check the robustness of the results of FCV. In Table~\ref{tab:school-epsilon}, $\varepsilon$ is changed to 0.1 and 0.2, with all other settings unchanged. FCV selects 9 in 15 rounds when $\varepsilon=0.1$ and in 19 rounds when $\varepsilon=0.2$. In the remaining rounds, it selects the adjacent values 10 (five rounds when $\varepsilon=0.1$) or 8 (one round when $\varepsilon=0.2$).

\begin{table}[!htbp]
  \centering
  \caption{Frequencies of the numbers of communities selected by FCV over 20 rounds for different values of $\varepsilon$.}
  \label{tab:school-epsilon}
  \begingroup
  \FCVtablesetup
  \setlength{\tabcolsep}{12pt}
  \begin{tabular}{@{}cccccc@{}}
    \toprule
    $\varepsilon$ & $k=8$ & 9 & 10 & 12 & 16 \\
    \midrule
    0.05 & 0 & 17 & 1 & 1 & 1 \\
    0.1 & 0 & 15 & 5 & 0 & 0 \\
    0.2 & 1 & 19 & 0 & 0 & 0 \\
    \bottomrule
  \end{tabular}
  \endgroup
\end{table}

In addition to the high school network, we analyze in the Supplementary Materials the InVS15 workplace contact network \citep{GenoisBarrat2018}, which illustrates the performance of FCV when the community sizes are unbalanced. The department sizes of this network are highly unequal (12 departments, with 57 employees in the largest and two in the smallest). When the SBM is fitted in the same way, the median number of communities selected by FCV is smaller than that of ECV and NCV, and the partitions selected by FCV split the five large departments less often and more often group the employees of small departments with employees of other departments.

\section{Discussion}\label{sec:discussion}

A host of methods have been developed for estimating network models, such as spectral clustering for the SBM \citep{LeiRinaldo2015}, estimation of the latent positions in the RDPG \citep{Athreya2018}, and fitting of latent space models \citep{MaMaYuan2020}. However, most of these methods assume that the number of communities or the rank is known. Selection methods based on the likelihood or on eigenvalues are usually tailored to particular network models. NCV splits the nodes into folds and holds out the node pairs within one fold at a time. ECV holds out a random subset of node pairs. Either way, the training adjacency matrix is incomplete.

To address these issues, we have proposed fission cross-validation (FCV). FCV builds on data fission for the Bernoulli distribution. It flips the edge of each node pair with a small probability to obtain a training network and validates the candidate models using the conditional distribution of the original network. Unlike splitting the data by nodes or node pairs, fission divides the information in each node pair between training and validation. The training network still contains all node pairs, so the candidate models can be fitted to it directly without completion. We have applied FCV to the RDPG, the SBM, and the LEM and shown that the probability that FCV underestimates the rank, the number of communities, or the embedding dimension tends to zero. For the LEM, we have also established the convergence rate of the maximum likelihood estimator after fission. The simulations show that FCV is generally more accurate than ECV and NCV, that its selections agree more across repeated splits than those of ECV, and that it takes less computing time than ECV. In the real data analysis, the results of FCV are also more interpretable.

Several issues remain to be addressed. First, as with NCV and ECV, our theoretical results are one-sided and rule out only underestimation. In the simulations for the SBM, the errors of FCV are mostly overestimation. How to rule out overestimation and establish selection consistency remains an open question. Second, smaller values of the fission parameter $\varepsilon$ leave less information for validation. As $\varepsilon$ approaches $1/2$, the differences in connection probabilities across node pairs in the training network shrink. A data-driven rule for choosing the fission parameter would be welcome. Third, we treat the DCSBM as a special case of low-rank models and select its number of communities by Algorithm~\ref{alg:rdpg}. Developing a community detection algorithm specifically for the DCSBM and establishing its theoretical properties is a promising direction. These issues are beyond the scope of this article, and we leave them for future research.

\bibliography{references}

\end{document}